\documentclass[trackchanges,twocolumn]{aastex701}
\hypersetup{linkcolor=red,citecolor=green,filecolor=cyan,urlcolor=magenta}
\usepackage{multirow}

\newcommand{\Ms}{{\rm \, M}_\odot}
\newcommand{\bpop}{\textsc{B-pop~}}

\newcommand{\sevn}{\textsc{SEvN~}}

\newcommand{\kms}{{\rm ~km~s^{-1}}}

\revised{\today}
\submitjournal{ApJL}

\begin{document}

\title{Fast intermediate-mass black hole growth via repeated mergers of Population III and II stellar black holes}

\author[orcid=0000-0002-3987-0519,sname='Arca Sedda']{Manuel Arca Sedda}
\affiliation{Gran Sasso Science Institute, V.le Francesco Crispi 7, I-00067 L'Aquila}
\affiliation{INFN - Laboratori Nazionali del Gran Sasso, I-67100 Assergi, Italy}
\affiliation{INAF - Osservatorio Astronomico di Roma, I-00040 Monte Porzio Catone (Rome), Italy}
\email[show]{manuel.arcasedda@gssi.it}  

\author[orcid=0000-0001-6106-7821, sname='Lupi']{Alessandro Lupi} 
\affiliation{Como Lake Center for Astrophysics, DiSAT, Universit\`a degli Studi dell'Insubria, via Valleggio 11, I-22100 Como, Italy}
\affiliation{INFN, Sezione di Milano-Bicocca, Piazza della Scienza 3, I-20126 Milano, Italy}
\affiliation{INAF, Osservatorio di Astrofisica e Scienza dello Spazio di Bologna, Via Gobetti 93/3, IT-40129 Bologna, Italy
}
\email{alessandro.lupi@uninsubria.it}

\begin{abstract}
Observations of supermassive black hole (SMBH) candidates at redshifts \(z>7\), enabled by the James Webb Space Telescope, challenge current theoretical models of SMBH formation and early-galaxy evolution. Light black-hole seeds, possibly the remnants of massive Population III stars, represent viable building blocks for SMBHs. However, most theoretical models predict that these seeds form in environments whose gravitational potentials are too shallow to ensure their retention and sustain efficient long-term growth. In this work, we explore an alternative scenario in which black holes formed during early episodes of Population III star formation are captured by star clusters that subsequently form in the same protogalaxy. We show that Population III seeds with masses $>100\Ms$ can grow to $10^3–10^4\Ms$ over timescales of $10-300$ Myr through repeated mergers with black holes originating from Population II stars, provided that their host clusters have masses $> 10^6\Ms$ and half-mass radii $\lesssim 1$ pc. We apply this scenario to Cosmic Gems Arc and globular cluster models, showing that it can lead to the rapid formation of IMBHs as massive as $10^4\Ms$. This scenario reduces the need for sustained accretion at or above the Eddington limit and circumvents some of the uncertainties associated with the formation of heavy black-hole seeds.
\end{abstract}



\section{Introduction} 
\label{sec:intro}

Massive black holes (MBHs) with masses $\gtrsim10^6\Ms$ are ubiquitously detected at $z\gtrsim7$, when the Universe was $\lesssim1$ Gyr old \citep[e.g.,][]{greene2020,maiolino2024,akins2025,greene2026,umeda2026}. Their early appearance requires rapid seed formation and growth \citep[dynamical heating,][]{alexander2014,lupi2016,inayoshi2020,volonteri2021,shi2024}.

The two main formation channels propose MBHs form from either “heavy” or “light” seeds. Heavy seeds ($\gtrsim10^4\Ms$) may form in atomic-cooling haloes where $H_2$ formation is suppressed by Lyman-Werner irradiation \citep[e.g.][]{inayoshi2015,argawal2016} or strong inflows \citep[e.g.,][]{regan2020,lupi2021}. Light seeds are remnants of massive, metal-free Population~III (Pop~III) stars, with characteristic masses $\sim10^2\Ms$ \citep[e.g.,][]{2001ApJ...551L..27M,tanaka2009,hirano2015,stacy2016,natarajan2021}. Their growth requires sustained (super-)Eddington accretion over extended periods \citep[e.g.,][]{2014ApJ...784L..38M,alexander2014,shi2024,mehta2026}, while inefficient dynamical friction can leave them wandering far from dense galactic centers \citep[e.g.,][]{pfister2019,2019AAS...23335120B,ma2021}.

In recent years, the James Webb Space Telescope (JWST) has revealed compact star clusters at redshift $z\sim 10$, so-called Cosmic Gems Arc clusters \citep[CGA,][]{2024Natur.632..513A,2026A&A...705A.173M}, and the peculiar population of ``Little Red Dots'' \citep[LRDs][]{2024ApJ...963..129M,2026arXiv260215935C}, renewing interest in alternative scenarios in which intermediate-mass black holes (IMBHs) with masses $10^{3-4}\Ms$ -- midpoint between light and heavy seeds -- dynamically form in dense star clusters and grow to MBH sizes. However, this ``dynamical formation'' requires either short relaxation times or high density. 

Runaway stellar collisions can produce a very massive star if the core collapse timescale is shorter than the lifetime of massive stars ($\sim 5$ Myr), but reaching $\gtrsim10^3$--$10^4\Ms$ generally requires $M_{\rm cl}>10^5\Ms$ and $R_{\rm HM}<0.3$ pc, and the outcome depends on uncertain collision, wind, and stellar-evolution physics \citep[e.g.,][]{2023MNRAS.526..429A,2024MNRAS.531.3770R,2025A&A...704A.321V,2026MNRAS.549ag986R}. Hierarchical mergers of stellar-mass black holes (BHs) instead require escape velocities $\gtrsim300\kms$ or core densities $\gtrsim10^7\Ms\,{\rm pc}^{-3}$ to retain merger remnants \citep[e.g.,][]{2019MNRAS.486.5008A,2023MNRAS.520.5259A,2023MNRAS.523.4227A,2023PhRvD.108h3012K,2026A&A...708A.200P,2026arXiv260320430A}. We place these scenario in the context of current observational limits in Appendix \ref{app:dynamics}.

\begin{figure*}
    \centering
    \includegraphics[width=\linewidth]{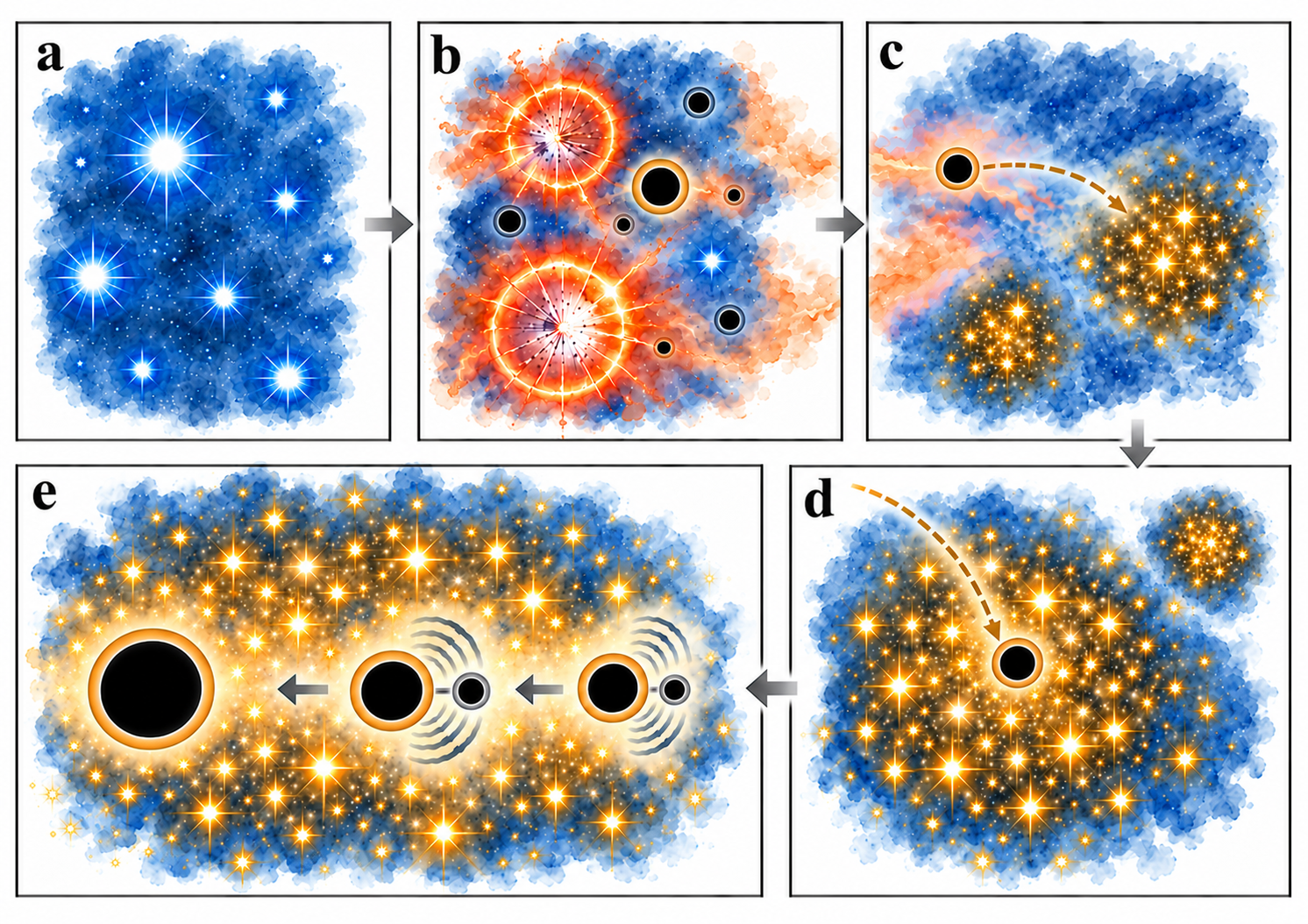}
    \caption{Sketch of the proposed model. a) Population III stars form in a low-density nursery. b) Massive members undergo supernova and/or collapse to black holes. c) The next generation of stars forms in clustered environments. d) Some clusters capture a black hole from the previous generation. e) The Population III black hole undergoes repeated mergers with the leftover of the second generation of stars, growing up to intermediate-mass sizes.}
    \label{fig:sketch}
\end{figure*}

Here we consider a potential way to alleviate these requirements, proposing a scenario in which Pop~III remnants are captured by a later, more metal-rich (Population~II, or Pop~II) stellar cluster \citep{2021MNRAS.506.5451L}. If the Pop~III seed is more massive than Pop~II BHs, the merger chain avoids an initial sequence of nearly equal-mass mergers, which produce the strongest gravitational-wave (GW) recoil kicks, enhancing the seed retention probability and providing a more fertile environment for a rapid and sustained IMBH growth. Figure \ref{fig:sketch} shows a schematic representation of the proposed model.
We quantify the efficiency, timescale, and mass scale of this channel and connect it to observed nuclear star clusters (NCs), LRDs, globular clusters (GCs) and high-redshift compact clusters.

\section{Method}
\label{sec:methods}

We use the \bpop code \citep[Binary merger POPulations][]{2019MNRAS.482.2991A,2020ApJ...894..133A,2023MNRAS.520.5259A,2026arXiv260320430A} to follow a central BH through repeated pairing, dynamical hardening, GW-driven coalescence, recoil, and dynamical-friction return in an evolving star cluster. In \bpop models, the star cluster undergoes core collapse and rebound, relaxation-driven expansion, and mass loss, while a merger chain continues until the remnant is ejected, the cluster dissolves, or the BH reservoir is exhausted.

We sample cluster properties on a grid, assuming masses $M_{\rm cl}=10^5,10^6,5\times10^6,10^7,$ and $5\times10^7\Ms$ and initial half-mass radii $R_{\rm HM}=0.1,0.5,1,$ and $3$ pc. Each cluster initially hosts a $m_{\rm seed}=30,100,$ or $300\Ms$ BH, representing a Pop~III remnant captured during cluster assembly. We compute $1,000$ realizations for each $(m_{\rm seed},M_{\rm cl},R_{\rm HM})$ combination. Our cluster models follow a Plummer profile \citep{1911MNRAS..71..460P}, with central density $\rho_{\rm cl}=0.535M_{\rm cl}/R_{\rm HM}^3$ and escape velocity
\begin{equation}
 v_{\rm esc}=40\kms
 \left(\frac{M_{\rm cl}}{10^5\Ms}\right)^{1/3}
 \left(\frac{\rho_{\rm cl}}{10^5\Ms\,{\rm pc}^{-3}}\right)^{1/6}.
 \label{eq:vesc}
\end{equation}
Both $v_{\rm esc}$ and the density evolve as the cluster loses mass and expands. Each cluster forms a number of BHs given by
\begin{equation}
 N_{\rm BH}=f_{\rm BH}f_{\rm ret}f_{\rm encl}M_{\rm cl},
 \label{eq:nbhs}
\end{equation}
where $f_{\rm BH}=(8\pm0.8)\times10^{-4}\Ms^{-1}$ follows a Kroupa initial mass function \citep{2001MNRAS.322..231K}, $f_{\rm ret}=0.5\pm0.3$ is the retention fraction \citep{2015PhRvL.115e1101R,2018MNRAS.479.4652A}, and $f_{\rm encl}$ is the mass fraction within the cluster scale radius. We add a $10\%$ scatter to quantify the impact of uncertain number statistics, segregation of massive stars, and early cluster dynamics. Pop~II BH masses are drawn from \sevn catalogues at $Z=0.0002$ \citep{2015MNRAS.451.4086S,2019MNRAS.485..889S,2023MNRAS.524..426I}, assigning equal probability to single- and binary-star progenitors and retaining only remnants whose natal kicks are below $v_{\rm esc}$. 
To assess the impact of massive Pop III seeds on IMBHs, we focus on three fundamental questions:
\begin{itemize}
    \item how does the IMBH formation efficiency depend on the Pop III seed mass and the properties of the host environment?
    \item how long does it take for an IMBH to grow?
    \item what is the typical mass attained by the IMBHs?
\end{itemize}

\subsection{IMBH formation efficiency and growth time}

We quantify the growth efficiency through the parameter $f_{1000}$, representing the fraction of simulations in which an IMBH more massive than $m_{\rm IMBH}\geq 1000\Ms$ forms. In $10^5\Ms$ clusters, GW recoils eject the remnant after the first or second merger, preventing IMBH formation in all models. At $M_{\rm cl}=10^6\Ms$, growth occurs only for $300\Ms$ seeds and is usually inefficient unless the cluster is extremely compact.

\begin{figure}
    \centering
    \includegraphics[width=\columnwidth]{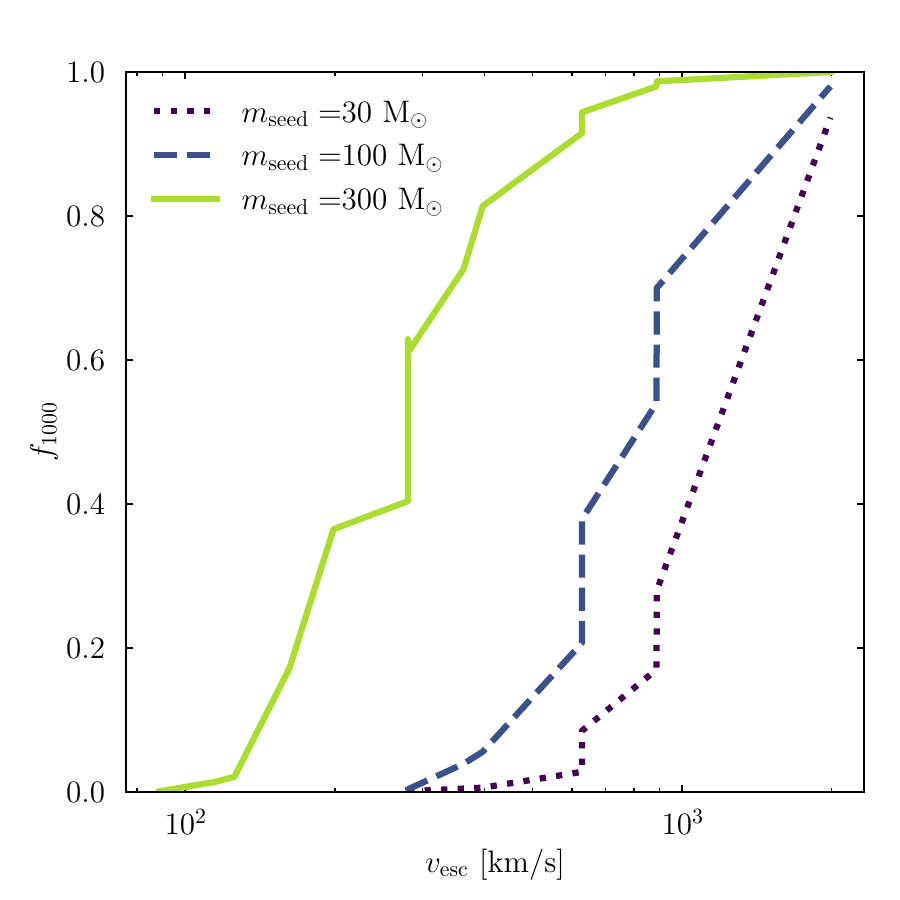}
    \caption{Fraction of realizations producing an IMBH above $10^3\Ms$ ($f_{1000}$) for $m_{\rm seed}=30\Ms$ (purple dotted), $100\Ms$ (blue dashed), and $300\Ms$ (green solid) , as a function of the cluster initial escape velocity.}
    \label{fig:fimbh}
\end{figure}

The outcome at larger cluster masses is governed primarily by $m_{\rm seed}$ and $v_{\rm esc}$: increasing the seed mass reduces the binary mass ratio, hence leading to weaker GW recoils. Figure~\ref{fig:fimbh} shows indeed that a $300\Ms$ seed begins to grow efficiently at $v_{\rm esc}\sim100\kms$ and reaches $f_{1000}>0.5$ above $\sim300\kms$. Achieving comparable efficiency with lighter seeds ($30$--$100\Ms$) requires more extreme environments with $v_{\rm esc}\gtrsim800$--$1000\kms$. This parameter closely tracks also the fraction of models in which the central seed undergoes a ``catastrophic'' growth phase and consumes most of the available BH reservoir.  

To quantify the time needed for an IMBH to grow, we monitor two parameters: the growth time, $\Delta T_{1000}$, i.e. the time interval over which the IMBH reaches $10^3\Ms$, and the {\it heavy seed redshift}, $z_{1000}$, defined as the redshift at which the IMBH mass surpasses this mass threshold.

\begin{figure}
    \centering
    \includegraphics[width=\linewidth]{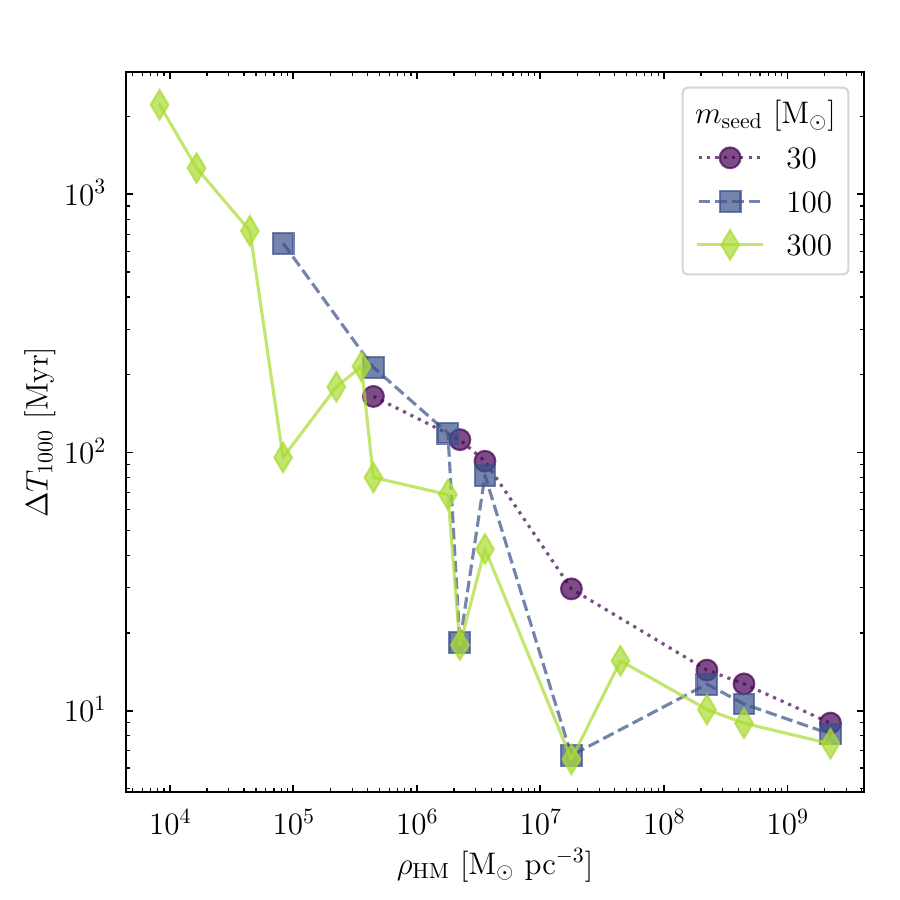}
    \caption{Median growth time, i.e. the time for IMBHs to reach $10^3\Ms$ ($\Delta T_{1000}$), as a function of the initial cluster density evaluated within the half-mass radius, $\rho_{\rm HM}$.}
    \label{fig:time}
\end{figure}

Figure~\ref{fig:time} shows that the median growth time $\Delta T_{1000}$ decreases steeply with the initial half-mass density. In low-density environments, $\rho_{\rm HM}\sim10^4\Ms\,{\rm pc}^{-3}$, we find that only the heaviest seeds can efficiently grow, requiring timescales $\gtrsim 1 $ Gyr. Above $10^6\Ms\,{\rm pc}^{-3}$, the growth is much faster, with $\Delta T_{1000}\simeq 100$ Myr. Note that at fixed density, changing the seed mass alters $\Delta T_{1000}$ by only a factor 
of a few. Assuming that the Pop~II cluster forms at $z=20$ \citep{2025arXiv250606139L}, our models show that IMBHs can reach masses $>10^3\Ms$ already at $z=14$, and in most cases by $z=6$. Table \ref{tab:mod} summarizes the values of $z_{1000}$ and $f_{1000}$ for all investigated cases.

\begin{table*}
    \caption{Properties of investigated models and IMBH formation efficiency.}
    \hspace{-1.6cm}
    \begin{tabular}{cccccc|cc|cc|cc}
  
        \hline\hline
        $M_{\rm cl}$ & $R_{\rm HM}$ & $\rho_{\rm cl}$ & $v_{\rm esc}$ & $T_{\rm rlx}$& $T_{\rm cc}$ &\multicolumn{6}{c}{$m_{\rm seed}$} \\
        \hline
        $\Ms$& pc & $10^6\Ms$ pc$^{-3}$ & km$/$s &Myr& Myr &\multicolumn{2}{c}{$30\Ms$} & \multicolumn{2}{c}{$100\Ms$} & \multicolumn{2}{c}{$300\Ms$}  \\
        \hline
        & & & & & &$f_{\rm 1000}$ & $z_{\rm 1000}$ &$f_{\rm 1000}$ & $z_{\rm 1000}$ &$f_{\rm 1000}$ & $z_{\rm 1000}$ \\         
        \hline
        $10^5$ & $0.1$ & $ 12$          & $ 114$ & $2.65 $ & $0.032$ & - & - & - & - & - & -  \\ 
        $10^5$ & $0.5$ & $ 0.09$        & $ 51$ & $29.6 $ & $0.36 $ & - & - & - & - & - & -  \\ 
        $10^5$ & $1.0$ & $ 0.01$        & $ 36$ & $83.8 $ & $1    $ & - & - & - & - & - & -  \\ 
        $10^5$ & $3.0$ & $ 0.0004$      & $ 21$ & $435  $ & $5.2  $ & - & - & - & - & - & -  \\ 
        \hline
        $10^6$ & $0.1$ & $ 119$         & $ 360$ & $6.7 $ & $0.066 $ & - & - & - & - & $0.40$ & $18.9$\\ 
        $10^6$ & $0.5$ & $ 0.95$        & $ 161$ & $75.1 $ & $0.73 $ & - & - & - & - & $0.02$ & $11.4$\\ 
        $10^6$ & $1.0$ & $ 0.12$        & $ 113$ & $ 212 $ & $2.1  $ & - & - & - & - & $0.001$ & $6.2$\\ 
        $10^6$ & $3.0$ & $ 0.004$       & $ 66$ & $1104 $ & $10.8 $ & - & - & - & - & - & -  \\ 
        \hline
        $5\times 10^6$ & $0.1$ & $596 $ & $ 807$ & $10.9 $ & $0.1 $ & $0.03$ & $18.9$ & $0.21$ & $19.1$ & $0.92$ & $19.2$ \\ 
        $5\times 10^6$ & $0.5$ & $4.8 $ & $ 361$ & $122  $ & $1.1 $ & - & - & $0.004$ & $13.9$ & $0.61$ & $15.9$\\ 
        $5\times 10^6$ & $1.0$ & $0.6 $ & $ 255$ & $344  $ & $3.1 $ & - & - & - & - & $0.37$ & $12.2$ \\ 
        $5\times 10^6$ & $3.0$ & $0.02$ & $ 147$ & $1786 $ & $16.3 $ & - & - & - & - & $0.014$ & $2.7$\\ 
        \hline
        $10^7$ & $0.1$ & $ 1193$        & $ 1140$ & $17.7 $ & $0.15$& $0.17 $ &$19.1$ &$0.54 $ &$ 19.2 $& $0.98 $ &$19.3 $\\
        $10^7$ & $0.5$ & $ 9.5$         & $ 510$ & $198 $ & $ 1.7$ & $0.006$ &$14.9$ &$0.056$ &$15.4 $& $0.81$ &$17.2$\\
        $10^7$ & $1.0$ & $ 1.2$         & $ 360$ & $561 $ & $ 4.9$ & $0.001$ &$12.6$ &$0.007$ &$11.4$ & $0.63$ &$ 15.4$\\
        $10^7$ & $3.0$ & $ 0.04$        & $ 208$ & $2914$ & $ 25.3$ & - & - & - & - & $0.17$ & $4.2$ \\
        \hline
        $5\times10^7$ & $0.1$ &  $5968 $& $ 2551$ & $29.1 $ &$ 0.24$ & $0.94$ & $19.3$ & $0.98$ & $19.4$ & $1$ & $19.4$ \\
        $5\times10^7$ & $0.5$ &  $48 $  & $ 1141$ & $326 $ & $ 2.7$  &$0.28$ & $18.0$ &$0.7$ & $19.5$&$0.99$& $19.5$ \\
        $5\times10^7$ & $1.0$ &  $6 $   & $ 807$ & $921$ & $ 7.7$   &$0.09$& $14.2$ & $0.38$ & $18.7$ & $0.94$ & $18.7$ \\
        $5\times10^7$ & $3.0$ & $0.2 $  & $ 466$ & $4785$& $39.8$   & - & - & $0.04$ & $6.6$ & $0.73$ & $14.8$ \\
        \hline
    \end{tabular}    
	\tablecomments{Column 1: cluster mass. Column 2: half-mass radius. Column 3: half-mass density. Column 4: central escape velocity. Column 5: relaxation time at half-mass radius. Column 6: core-collapse time. Column 7: for different values of the seed mass, each sub-column refers to the fraction of models in which the IMBH mass exceeds $10^3\Ms$ and redshift at which this happens, respectively.}    
    \label{tab:mod}
\end{table*}

\subsection{An $M-\sigma$ relation for IMBH seeds}

The final mass of the IMBH critically depends on the environment. In $\gtrsim 35\%$ of cluster models with masses $>10^6\Ms$ and half-mass radii $\lesssim 1$ pc, a seed with an initial mass of $300\Ms$ reaches final masses $m_{\rm IMBH} \sim 10^4-10^6\Ms$. For lighter seeds, this percentage drastically reduces down to $0.1-10\%$, hence highlighting the critical impact of the seed mass in determining the terminal IMBH properties. Further details about IMBH mass distributions and representative merger tracks are shown in Appendix~\ref{app:growth}.

Our models suggest that a Pop~III seed can grow up to supermassive size, but does this occur rapidly enough to explain the masses of the farthest SMBH known, like GN-z11 at $z=10.6$ \citep{maiolino2024}?

\begin{figure}
    \centering
    \includegraphics[width=\columnwidth]{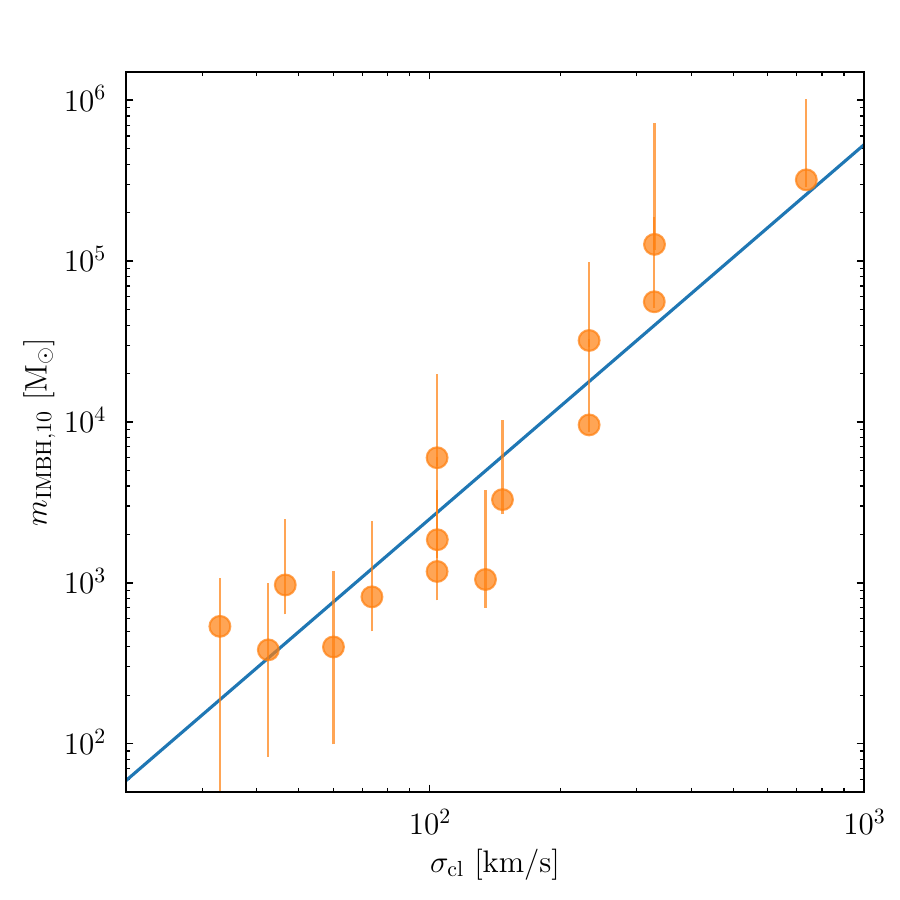}
    \caption{Median IMBH mass at $z=10$ versus initial cluster escape velocity for successful $300\Ms$-seed models. The line shows Equation~(\ref{eq:scal}).}
    \label{fig:IMBHz10}
\end{figure}

We address this question by measuring the median IMBH mass after $290$ Myr, the interval from $z=20$ to $z=10$, using the $m_{\rm seed}=300\Ms$ models that reach $10^3\Ms$. As shown in Figure \ref{fig:IMBHz10}, the median IMBH mass tightly correlates with the initial central velocity dispersion\footnote{Note that for a Plummer sphere, the central velocity dispersion directly relates to the escape velocity as $\sigma_{\rm cl} = v_{\rm esc}/\sqrt{12}$.} following a power-law
\begin{equation}
 \log_{10}\!\left(\frac{m_{\rm IMBH,10}}{\Ms}\right)
 =\alpha\log_{10}\!\left(\frac{\sigma_{\rm cl}}{\kms}\right)-\beta,
 \label{eq:scal}
\end{equation}
where $\alpha=2.33\pm0.06$, $\beta=1.26\pm0.29$. Note that, by construction, at fixed value of the cluster half-mass radius, the IMBH mass scales as $M_{\rm cl}^{\alpha/2}$.

\subsection{Impact of seed growth on the final IMBH mass}
Most stellar evolution models suggest that the typical mass attainable by BHs formed from the collapse of Pop III stars is generally smaller than $100-300 \Ms$, depending whether these objects formed from single stars or in the aftermath of binary star collision and depending on their initial mass function \citep[e.g.][]{2023MNRAS.525.2891C}. However, formation in short-lived clusters through multiple stellar collisions \citep[e.g.][]{2026arXiv260703536M} or gaseous accretion \citep[e.g.][]{mehta2026}, could drive the rapid growth of Pop III BH seeds up to masses O($10^3\Ms$). To explore the long-term evolution of such massive seeds, we ran three additional models for a cluster mass of $(10^6,~10^7,~5\times10^7)\Ms$ and a half-mass radius of $1$ pc, assuming $m_{\rm seed} = 1,000 \Ms$. To quantify the IMBH growth efficiency in such models, we calculate the fraction of simulations producing a final IMBH heavier than $10^4\Ms$, or $f_{10000}$, and compare results with the corresponding models with $m_{\rm seed} = 300\Ms$. As summarized in Table \ref{tab:tab3}, increasing the seed mass increases the probability for the IMBH to grow. For reference, in clusters with $M_{\rm cl} = 10^6 \Ms$ and $R_{\rm HM} = 1$ pc, the fraction of models leading to an IMBH heavier to $>10^4\Ms$ raises from 0.001 for $m_{\rm seed} = 300\Ms$ to 0.715 for $m_{\rm seed} = 1,000\Ms$. 

\begin{table}
    \caption{Impact of pop III seed mass on the final IMBH mass.}
    \hspace{-1.6cm}

    \begin{tabular}{cccc}
    \hline\hline
    $M_{\rm cl}$ & $R_{\rm HM}$ & \multicolumn{2}{c}{$f_{10000}$}\\    
	\hline    
    \multirow{2}{*}{$\Ms$} & \multirow{2}{*}{pc} & \multicolumn{2}{c}{$m_{\rm seed}$}\\
          &    & $300\Ms$ & $10^3\Ms$ \\
    \hline
        $10^6$        & 1 & 0.001 & 0.715\\
        $10^7$        & 1 & 0.622 & 0.992\\
        $5\times 10^7$& 1 & 0.944 & 1\\
	\hline
    \end{tabular}
    \tablecomments{Column 1: cluster mass. Column 2: half-mass radius. Column 3: fraction of models with $m_{\rm seed} = 300\Ms$ for which the IMBH final mass exceeds $10^4\Ms$. Column 4: same as column 3, but assuming $m_{\rm seed} = 1,000\Ms$. }
    \label{tab:tab3}
    
\end{table}

\section{Fantastic IMBHs and where to find them}
\label{sec:discussion}

\begin{figure*}
    \centering
    \includegraphics[width=0.49\linewidth]{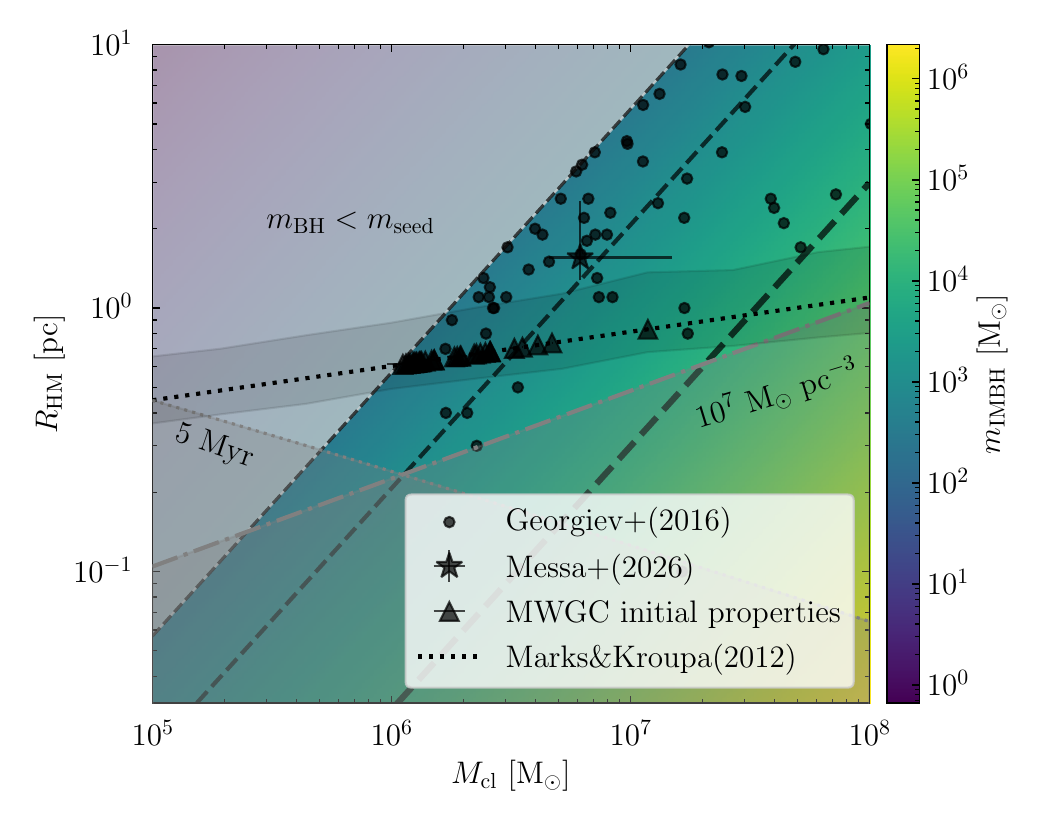}
    \includegraphics[width=0.49\linewidth]{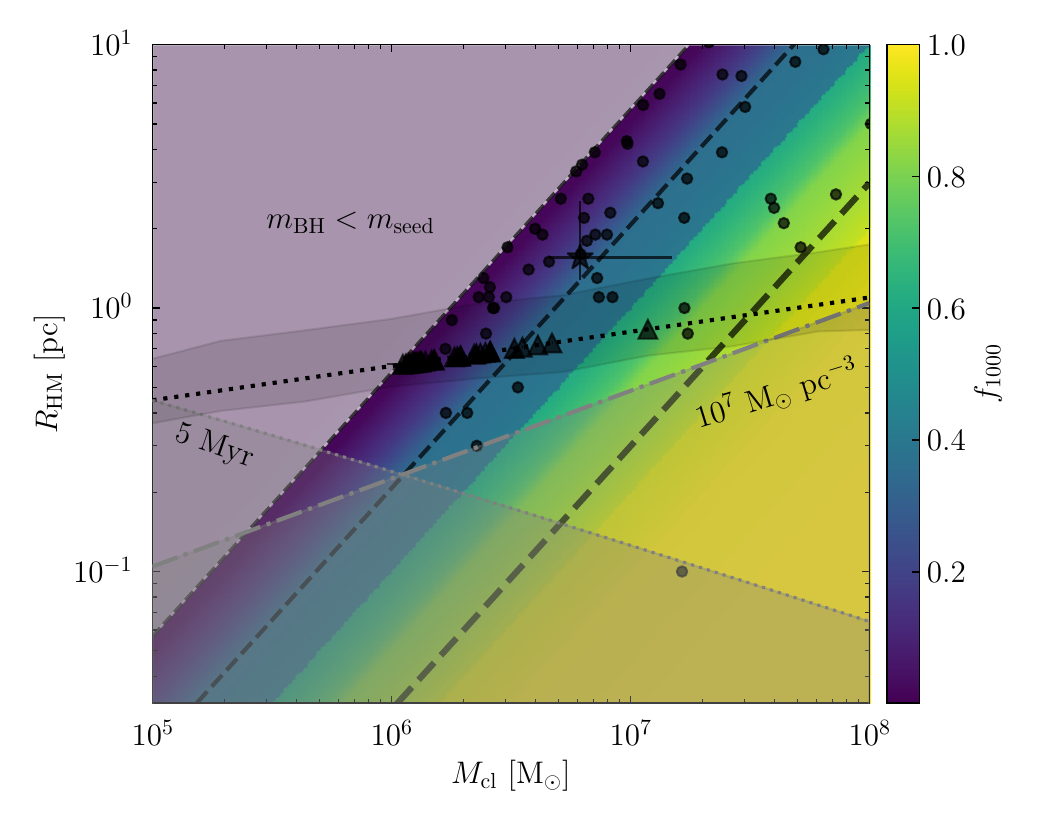}    
    \caption{Left panel: median IMBH mass from Equation~(\ref{eq:scal}) in the initial cluster mass--radius plane assuming a $m_{\rm seed} = 300\Ms$. Dashed contours mark $m_{\rm IMBH}=300$, $10^3$, and $10^4\Ms$. Shaded regions show approximate requirements for runaway stellar collisions and hierarchical mergers from ordinary BH seeds; the nearly horizontal band is the young-cluster mass--radius relation of \citet{2012A&A...543A...8M}. Points show observed systems for which the extrapolated mass exceeds $300\Ms$, specifically nuclear clusters \citep{2016MNRAS.457.2122G}, cosmic gems arc clusters \citep{2026A&A...705A.173M}, and Milky Way globular clusters \citep{1996AJ....112.1487H,2010arXiv1012.3224H, 2018MNRAS.473..909B} assuming that they lost $70\%$ of their initial mass and that their initial radius scaled with mass through the \cite{2012A&A...543A...8M} relation. Right panel: as in the left panel, but here the colormap shows the fraction of models producing an IMBH with terminal mass $\geq 10^3\Ms$, $f_{1000}$.}
    \label{fig:imbhmclu}
\end{figure*}

Figure~\ref{fig:imbhmclu} maps Equation~(\ref{eq:scal}) and the fraction of models producing a final IMBH with mass $>10^3\Ms$ onto the cluster mass--radius plane, comparing them with observed nuclear clusters (NCs) and Cosmic Gems Arc clusters for which our equation predicts an IMBH mass larger than the seed initial mass, $m_{\rm seed} = 300\Ms$, at $z=10$. Present-day properties of globular clusters (GCs) fall in the region $m_{\rm BH} < m_{\rm seed}$, but they are shaped by 13 Gyr of evolution, which likely caused intense mass-loss and expansion \citep{2018MNRAS.478.1520B}. Hence, the plot shows Milky Way GCs assuming they lost $70\%$ of their original mass, and had initial radii given by the \cite{2012A&A...543A...8M} mass-radius relation.

Unlike runaway collisions or merger chains starting from ordinary stellar-mass BHs -- for which the plot shows typical threshold values for cluster mass and half-mass radius -- our scenario favours the IMBH growth also in less extreme portions of the parameter space. About $30\%$ of the NCs in the adopted sample \citep{2016MNRAS.457.2122G} lie where the extrapolated mass exceeds $300\Ms$; among these, roughly $40\%$ yield $10^3$--$10^4\Ms$ already after $290$ Myr.  


\subsection{Cosmic Gems Arc Clusters and Globular Clusters}
\label{cga}

The star clusters in the Cosmic Gems Arc complex (CGA) at redshift $z\sim 10$, are young, with ages $\lesssim 30$ Myr, massive ($\sim 10^6-10^7\Ms$) and compact ($\sim 1$ pc in size) \citep{2024Natur.632..513A,2025ApJ...991...32B,2026A&A...705A.173M}. Given their properties, these objects may represent ancient GCs \citep{2026A&A...705A.171V}. CGA structural properties are largely unknown due to poor statistics and observational biases. Similarly, the initial properties of GCs are hard to constrain, as relaxation processes shaped their evolution over $>10$ Gyr lifespan. Hence, to explore IMBH growth in these environments we proceed agnostically, assuming an initial mass function, $p(M_{\rm cl})$, modelled through a power-law, $p(M_{\rm cl})\propto M_{\rm cl}^{-\alpha_{\rm MF}}$ with slope $\alpha_{\rm MF} = -2$, as suggested by observations of young clusters \citep{2003ARA&A..41...57L}, limited between $10^4-10^8\Ms$. Similarly, cluster radii are sampled adopting the mass-radius relation derived by \cite{2012A&A...543A...8M} for young clusters. We explore variations of these assumptions in Appendix \ref{app:models}.

Around $f_{\rm host} \simeq 0.002$ of all clusters in this model develop an IMBH heavier than $10^3\Ms$. Only clusters with masses $10^6-10^8\Ms$ can nurture an IMBH of such mass, hence explaining the relatively low fraction. The mass distribution of IMBHs after $290$ Myr of evolution in these clusters broadly spans the range $300-50,000\Ms$, with the most massive forming in the heaviest clusters.

Numerical simulations suggest that the number density of proto-GC at redsfhit $z > 4$ attains values in the range $n_{\rm GC} \sim (0.63-0.83){\rm~Mpc}^{-3}$ \citep{2020A&A...641A.132P,2023MNRAS.522.1726V}, whilst the local number density of GCs is $n_{\rm GC, 0}\sim (0.33-2.31){\rm~Mpc}^{-3}$ \citep[see e.g.][]{2016PhRvD..93h4029R}. According to our model, this implies a number density for IMBHs in (proto-)GCs of $n_{\rm IMBH, GC} \sim (1-4)\times 10^{-3} {\rm~Mpc}^{-3}$, where the upper limit is attained assuming local GC number density. 

Applying this approach to CGA clusters leads to a probability $10-80\%$ to form an IMBH more massive than $10^3\Ms$. Given the observed age and half-mass density of the most massive cluster in the sample, we expect that an IMBH could have already grown to $\gtrsim 10^3\Ms$. 

In the case of Milky Way GCs, instead, assuming they lost $70\%$ of their initial mass due to long-term evolution \citep{2018MNRAS.478.1520B}, we find that $0.35$ among them have properties such to grow IMBHs $10^3-10^4\Ms$, most of which can grow within $290$ Myr since formation. For an Omega Centauri-like cluster, with present-day mass $\sim 3.5\times 10^6\Ms$ \citep{2018MNRAS.478.1520B}, this model predicts an IMBH with mass Log$(m_{\rm IMBH,\Omega}/\Ms)=3.6_{-0.5}^{+0.5}$, with uncertainties bracketing the $90\%$ credible interval, comparable to the mass inferred from a recent re-analysis of decade long Hubble Space Telescope observations \citep{2024Natur.631..285H}. In Appendix \ref{app:obs}, we present in more details the limits of IMBH masses in CGA clusters and a selected sample of GCs, namely $\Omega$ Centauri, 47 Tucanae, Terzan 5, M62, and NGC6388, showing how all these systems may have properties such to accommodate the fast growth of IMBHs as massive as $10^4\Ms$.

\subsection{Galactic nuclei, nuclear clusters, and little red dots}
\label{nsc}

Almost ubiquitously found in galactic nuclei, NCs represent the densest stellar system known in the Universe \citep{2016MNRAS.457.2122G,2020A&ARv..28....4N}.
Similarly to GCs, the physical mechanisms driving NC formation are not yet understood, making it hard to assess their formation history, but they exhibit scaling relations with the host galaxy stellar mass that can be used to infer their masses and sizes. Although these scaling relations are robustly constrained in the local Universe, at high redshift instruments' resolution is insufficient to disentangle NCs from their host galaxy, thereby inhibiting the determination of analogous scaling relations. Nonetheless, recent studies suggested that NCs at high-redshift can make up to $20\%$ of the galaxy stellar mass \citep[e.g.][]{2025OJAp....8E.146G}, especially during the formation process, when the coupled growth of NC and the central BH could make them appear as Little Red Dots \citep[see e.g.][]{2025arXiv251021709K}. 

To constrain IMBH properties in NCs, we sample galaxy masses between $10^7$ and $10^{11}\Ms$ from observed stellar-mass functions at $z=0$ \citep{2016ApJ...830...83C}, $8$ \citep{2021ApJ...922...29S}, and $10$ \citep{2024ApJ...961..207N}. From the galaxy mass, we retrieve the NC masses and radii from local scaling relations at redshift $z=0$ \citep{2010MNRAS.406.1967G}. At high redshift, instead, we adopt $M_{\rm NC}=0.2M_*$ \citep{2025OJAp....8E.146G} and the \cite{2012A&A...543A...8M} mass--radius relation.

\begin{figure}
    \centering
    \includegraphics[width=\linewidth]{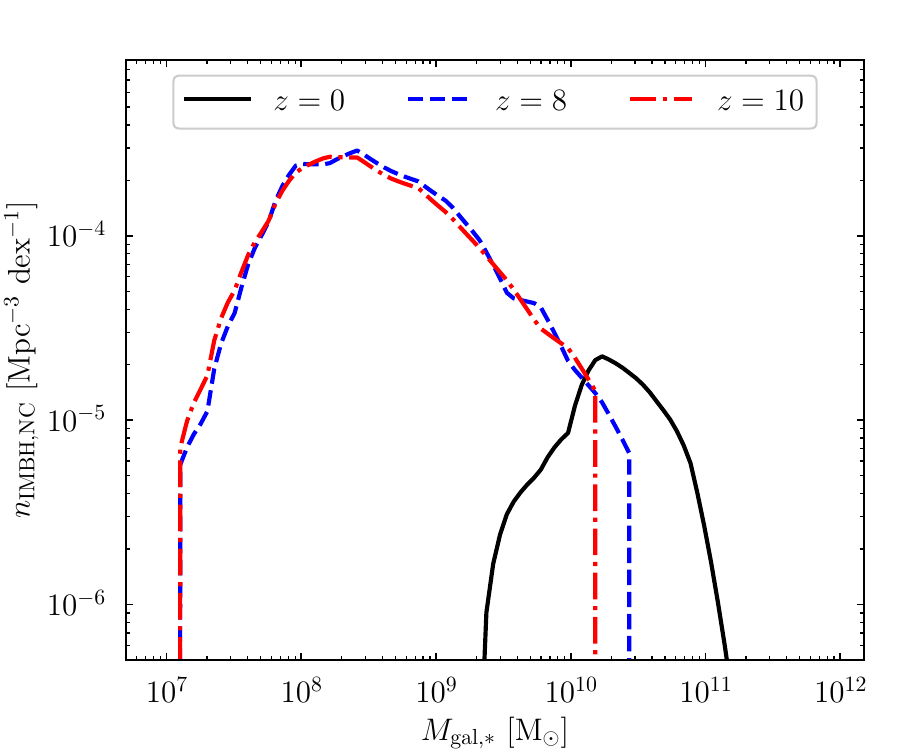}
    \caption{Comoving density of galaxies whose inferred NCs can sustain rapid IMBH growth, assuming unit NC occupation. Curves use galaxy stellar-mass functions at $z=0$ \citep{2016ApJ...830...83C}, $z=8$ \citep{2024ApJ...961..207N}, and $z=10$ \citep{2021ApJ...922...29S}.}
    \label{fig:ndens}
\end{figure}

Under these assumptions, approximately $2\%$ of local NCs and $5\%$ of NCs at $z=8$--$10$ can produce an IMBH. 
The comoving density of NCs with properties conducive to rapid IMBH growth is shown in Figure~\ref{fig:ndens}, assuming that all galaxies host a central NC. More likely, the real number density will be scaled down by a factor $f_{\rm NC}$, representing the NC occupation fraction. At $z=10$ we obtain $n_{\rm IMBH,NC}\simeq3\times10^{-4}f_{\rm NC}\,\mathrm{cMpc}^{-3}$. This is close to the inferred LRD abundance, $n_{\rm LRD}\sim10^{-5}$--$10^{-4}\,\mathrm{cMpc}^{-3}$ \citep{2024ApJ...968...38K,akins2025}. Although this agreement alone does not establish a physical association, it suggests a potentially interesting connection between the early dynamical evolution of dense galactic nuclei and the emergence of the enigmatic LRD population. 

We note that the IMBH mass spectrum critically depends on the assumed initial half-mass radius. At low-redshift, the distribution peaks around $(1-4)\times 10^3\Ms$, whereas assuming more compact clusters at high-redshifts leads to a shift in the IMBH mass distribution of one order of magnitude. We reinforce that this is the mass accrued over only 290 Myr of evolution. 

Even though not considered in the current work, these environments might also host significant gas reservoirs, that might further enhance the IMBH growth. A $10^3\Ms$ IMBH at $z\sim15$ could easily grow to $10^9\,\Ms$ by $z=6$, assuming continuous accretion at the Eddington limit, thus explaining the most massive quasars observed to date. Mild super-Eddington growth might further relax these constraints \citep[see, e.g.][]{lupi2024}, potentially matching high redshift sources as those in \citet{UHZ1} and \citet{GNZ11}.

\section{Conclusions}
\label{sec:conclusions}

The observation of SMBH candidates when the Universe was only a few $10^2$ Myr old poses serious challenges to formation mechanisms and galactic physics, requiring either the formation of heavy seeds through complex and uncertain hydrodynamical processes, or the development of runaway stellar collions and/or stellar BH mergers in dense environments. Considering observational limits on both low- and high-redshift star clusters, these conditions appear rather extreme, despite uncertainties and observation biases or (in)completeness.

In this work, we proposed an alternative scenario in which a moderately massive BH remnant of Population III stars is captured in a proto-cluster at high-redshift, thereby interacting with the BHs formed from the later generation of stars. 

We adopted the semi-analytic framework implemented in the \bpop population synthesis code to simulate the dynamical evolution of BBHs, from pairing to merger, alongside with the structural evolution of their host clusters. We performed a large suite of simulations, distributing the initial conditions on a grid, to assess: i) how frequently these environments can lead to a massive IMBH ($>10^3\Ms$) within a relatively short timescale ($\sim 290$ Myr, approximately the time interval between redshift $z=20$ and $z=10$); ii) what the typical growth timescale is; iii) what their mass spectrum is; iv) what relation can be established between the cluster properties and the IMBH mass. 

We leveraged these results to perform population synthesis applied to different classes of star cluster, from the dense clusters discovered in the Cosmic Gems Arc, to globular clusters in the Milky Way, and nuclear star clusters, discussing the latter also in the context of the origin of Little Red Dots. 

In the following, we summarize our main results:
\begin{itemize}

\item IMBH formation is generally inefficient for $M_{\rm cl}\leq10^6\Ms$ and, in more massive clusters, depends strongly on $m_{\rm seed}$ and $v_{\rm esc}$. In clusters with $M_{\rm cl} = 10^7\Ms$ and $R_{\rm HM} = 1$ pc, the fraction of models producing an IMBH heavier than $10^3\Ms$ is $f_{1000} \approx 0.007$ for seeds with a mass $m_{\rm seed} \leq 100\Ms$. However, this fraction rises to $f_{1000} = 0.63$ for $m_{\rm seed} = 300\Ms$. This trend is found in all models, suggesting that the heavier the seed the higher the IMBH formation efficiency [Table~\ref{tab:mod}; Figure~\ref{fig:fimbh}];

\item the time interval over which IMBHs reach $10^3\Ms$ decreases from $\sim2$ Gyr at $\rho_{\rm HM}\simeq10^4\Ms\,{\rm pc}^{-3}$ to $\sim10$--$20$ Myr above $10^7\Ms\,{\rm pc}^{-3}$. The density threshold for this to happen depends on the seed, lighter seeds can grow only at cluster densities $\sim3\times10^5\Ms\,{\rm pc}^{-3}$, while this threshold decreases to $\sim10^4\Ms\,{\rm pc}^{-3}$ for $m_{\rm seed}=300\Ms$ [Figure~\ref{fig:time}];

\item Considering a time-span of $290$ Myr---approximately the interval between $z=20$ and $z=10$---the median IMBH mass follows a tight power-law relation with the cluster central velocity dispersion [Figure~\ref{fig:IMBHz10}];

\item Applying these results to observed systems, and considering only $m_{\rm seed} = 300\Ms$, we find that $\sim30\%$ of observed NCs have present-day properties compatible with growth up to $\lesssim10^4\Ms$. Similarly, we find that CGA-like clusters have a probability $<80\%$ to nurture IMBHs, with the most massive possibly hosting an IMBH with $10^3-10^4\Ms$ already at present. Galactic GCs are too sparse to produce an IMBH in our model. However, if they lost $70\%$ of their initial mass and were more compact at formation, $35\%$ of GCs may lead to IMBHs with masses $300 - 10^4\Ms$. Under these assumptions, $\Omega$ Centauri could grow an IMBH with mass $\sim (0.12-1)\times 10^4\Ms$ in $\sim 290$ Myr;

\item At a population level, we modelled NCs at redshift $z=0, ~8, ~10$ following observed galaxy mass functions and NC-host scaling relations. At high redshift, we find a comoving number density $n_{\rm IMBH,NC}\simeq3\times10^{-4}f_{\rm NC}\,\mathrm{cMpc}^{-3}$ at $z=10$, where $f_{\rm NC}$ is the NC occupation fraction, with the number density distribution peaking at galaxy masses $10^8-10^9\Ms$. These properties are comparable to the observed comoving density and general properties of LRDs;

\item Similarly, we developed synthetic cluster populations representative of CGA clusters and possibly of Galactic GCs. Our models suggest that these clusters could form IMBHs with masses in the range $300-50,000\Ms$, mostly from clusters with masses $>10^6\Ms$, with an inferred comoving number density of $n_{\rm IMBH,GC}\simeq 10^{-3}\,\mathrm{cMpc}^{-3}$;

\end{itemize}

Our models suggest that stellar clusters with masses $\geq 10^7\Ms$ and sizes $< 1$ pc are ideal nurseries for the rapid growth of IMBHs from a massive seed $m_{\rm seed} = 300\Ms$. The masses attained in short time intervals, together with the possible presence of copious amount of gas in the environments, suggest that these objects can form at redshift $z > 10$ and rapidly grow up to SMBH sizes by redshift $z \sim 6$, providing a suitable route to explain the early emergence of SMBHs. 

\begin{acknowledgments}
MAS acknowledges funding from the European Union’s Horizon 2020 research and innovation programme under the Marie Skłodowska-Curie grant agreement No.~101025436 (project GRACE-BH) and from the MERAC Foundation through the 2023 MERAC prize. MAS acknowledges the ACME project which has received funding from the European Union's Horizon Europe Research and Innovation programme under Grant Agreement No.~101131928.

\end{acknowledgments}

\begin{contribution}

All authors contributed to the definition of the science case, the interpretation of the results and the drafting of the manuscript. The setup, simulations, and the analysis of the outputs has been performed by MAS.

\end{contribution}

\facilities{All simulations have been run on the two MERAC HPC Workstation at the GSSI, each equipped with an Intel Xeon CPU and two GPU NVIDIA A6000.}

\software{Simulations have been performed with the \texttt{B-POP} semi-analytic population synthesis code \citep{2019MNRAS.482.2991A,2020ApJ...894..133A,2023MNRAS.520.5259A,2026arXiv260320430A}. This work made use of the following software packages: \texttt{astropy} \citep{astropy:2013,astropy:2018,astropy:2022}, \texttt{Jupyter} \citep{2007CSE.....9c..21P,kluyver2016jupyter}, \texttt{matplotlib} \citep{Hunter:2007}, \texttt{numpy} \citep{numpy}, \texttt{pandas} \citep{mckinney-proc-scipy-2010,pandas_19340003}, \texttt{python} \citep{python}, and \texttt{scipy} \citep{2020SciPy-NMeth,scipy_18736568}.
Software citation information aggregated using \texttt{\href{https://www.tomwagg.com/software-citation-station/}{The Software Citation Station}} \citep{software-citation-station-paper,software-citation-station-zenodo}. We used OpenAI's ChatGPT \citep{openai2023chatgpt} to generate the schematic illustration in Figure \ref{fig:sketch} and to assist with streamlining and proofreading the manuscript.}


\appendix

\section{Runaway collisions or hierarchical mergers? The impact of dynamics.}
\label{app:dynamics}

The evolution of stellar systems with total mass $M_{\rm cl}$ and half-mass radius $R_{\rm HM}$ is regulated by continuous gravitational scatterings among their members. These interactions drive the system toward relaxation over a timescale
\citep{1987degc.book.....S, 2008gady.book.....B}:
\begin{equation}
    T_{\rm rlx} = \frac{0.78{\rm Gyr}}{\ln(\lambda M_{\rm cl}/m_{\rm av})}\frac{1\Ms}{m_{\rm av}}\left(\frac{{M}_{\rm cl}}{10^5\Ms}\right)^{1/2}\left(\frac{R_{\rm HM}}{1 {\rm pc}}\right)^{3/2},
\end{equation}
where the Couloumb logarithm parameter $\lambda \sim 0.11$ \citep[e.g.][]{2015MNRAS.454.3150G}.

Globally, the energy transfer among cluster members causes a progressive heating of the outer shells of the cluster and a contraction of the core, which culminates in the core-collapse time. If cluster members have different masses, this process is accelerated by mass-segregation, by which the most massive objects accumulate in the center while transferring their orbital energy to the lighter components. The resulting core-collapse hence occur in a fraction of the relaxation time, namely $t_{\rm cc} \simeq 0.2 T_{\rm rlx}$. 

If the collapse occurs on a timescale shorter than the lifetime of massive stars, the resulting density peak can enhance stellar collisions, driving the runaway growth of a very massive object that could eventually collapse to an IMBH \citep[as firstly proposed by the pioneering work of ][]{2002ApJ...576..899P}. After collapse, the cluster core re-bounces and expands, reducing the central density and velocity dispersion and, consequently, the collision rate. The onset of runaway collisions requires densities in the range $10^6-10^9\Ms$ pc$^{-3}$, with larger densities and a higher level of compactness required for more massive systems, owing to the $T_{\rm rlx} \propto M_{\rm cl}^{1/2}R_{\rm HM}^{1/3}$ dependency.

In clusters with long core-collapse times, mass-segregation drives the formation of a compact BH subsystem \citep[e.g.][]{1993ApJ...418..147L,2013MNRAS.432.2779B, 2016MNRAS.455...35A,2018MNRAS.479.4652A}. Frequent interactions among the BHs can occasionally lead to mergers, but GW recoil can eject the remnants unless the cluster has a large escape velocity or the merging objects have very different masses. 
The former condition requires that either the cluster is initially very compact and massive, or that it undergoes deep core-collapse after all massive stars have evolved into BHs. A merger remnant that is retained in the cluster can undergo further merger events, possibly establishing a hierarchical merger chain for which retention will become more and more favorable, because the mass ratio decreases at every new merger. 
This process can proceed in a runaway fashion if the cluster density exceeds $10^7\Ms$ pc$^{-3}$ \citep{2023MNRAS.520.5259A,2023MNRAS.523.4227A, paiella_letter_2025}. Alternatively, the process can proceed on secular scales, typically $> 1$ Gyr, provided that the first merger involves a highly asymmetric binary or the cluster escape velocity exceeds at least O$(10^2\kms)$, i.e. the maximum GW recoil for non-spinning compact objects \citep[see the recent work by][, and references therein]{2026PhRvD.113j4017I}. 

\begin{figure}
    \centering
    \includegraphics[width=\linewidth]{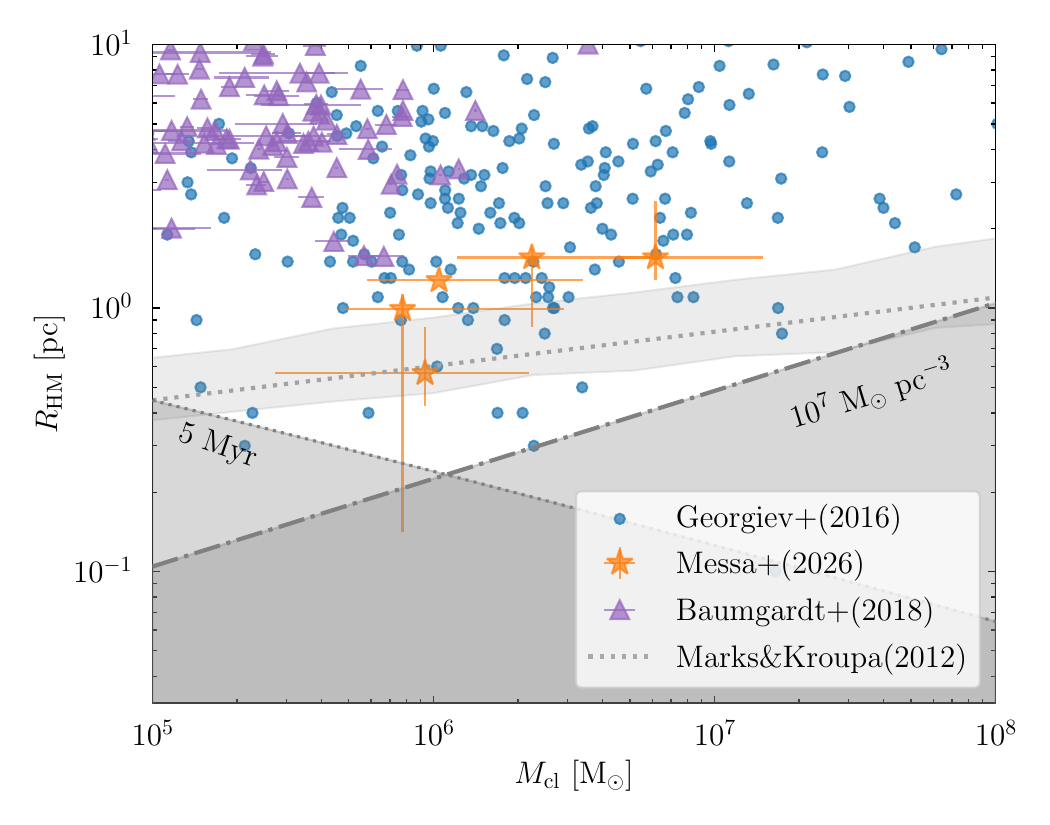}
    \caption{Total mass (x-axis) and half-mass radius (y-axis) for observed globular clusters \citep{2018MNRAS.478.1520B}, nuclear star clusters \citep{2016MNRAS.457.2122G}, and cosmic gems arc clusters \citep{2026A&A...705A.173M}. We exclude the errorbars on nuclear clusters for the sake of visibility. The median dashed line highlights the mass-radius relation from \cite{2012A&A...543A...8M}, the shaded area encompasses the 25-75th quantile obtained bootstrapping $10^4$ samples and varying the relation parameters within their errors.}
    \label{fig:general}
\end{figure}

The succesfull onset of runaway stellar collisions or hierarchical merger chains hence requires extreme densities, generally $>10^7\Ms$ pc$^{-3}$ in most cases. Figure \ref{fig:general} compares the typical masses and half-mass radii of present-day globular clusters \citep[GC,][]{2018MNRAS.478.1520B}, nuclear star clusters \citep[NCs][]{2016MNRAS.457.2122G}, and the star clusters in the cosmic gems arc \citep[CGAs][]{2026A&A...705A.173M}, against the threshold required for either runaway stellar collisions or catastrophic hierarchical BH mergers. We also add the typical mass-size relation inferred from observed young clusters \citep{2012A&A...543A...8M} for reference, i.e.
\begin{equation}
    \left(\frac{R_{\rm HM}}{1{\rm pc}}\right) = 0.10^{+0.07}_{-0.04} \left(\frac{M_{\rm cl}}{1\Ms}\right)^{0.13\pm0.04}.
\end{equation}
The plot clearly highlights how known clusters hardly match the requirement for IMBH nurseries, even taking into account their possible secular evolution. 

This apparent discrepancy among observed cluster properties and requirements for rapid IMBH growth is at the basis of our proposed scenario.

\section{The mass spectrum of IMBHs from runaway Pop~III+II mergers}
\label{app:growth}

\begin{figure}
    \centering
    \includegraphics[width=0.5\columnwidth]{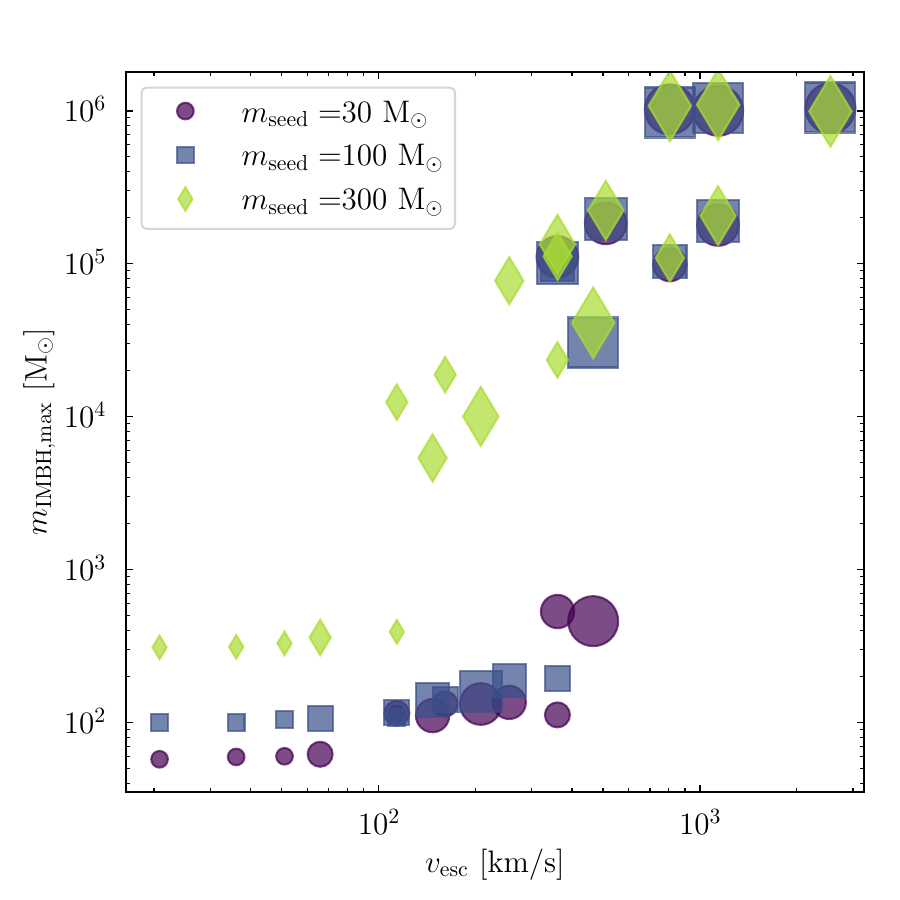}
    \caption{Maximum IMBH mass as a function of the cluster initial escape velocity, assuming a Pop III seed with a mass $m_{\rm seed} = 30\Ms$ (purple circles), $100\Ms$ (blue squares), or $300\Ms$ (green diamonds). Larger markers identify more massive clusters.}
    \label{fig:esca}
\end{figure}

Our models suggest that, depending on the seed mass, there may exist a threshold in the cluster escape velocity above which the IMBH formation proceeds in a runaway fashion. This effect is highlighted in Figure \ref{fig:esca}, which shows the maximum mass attained by the IMBH in all models, as a function of the escape velocity.

The minimum central escape velocity required for the onset of such ``catastrophic'' growth exceeds $v_{\rm esc,min} = 500$ km s$^{-1}$ for the lightest seeds assumed here ($m_{\rm seed}=30\Ms$) and decreases only to $\sim 300$ km s$^{-1}$ for slightly heavier seeds, $m_{\rm seed} = 100\Ms$. In both cases, though, the fraction of models that can eventually lead to an IMBH heavier than $10^3\Ms$ rarely exceeds $f_{\rm 1000} \simeq 0.1$, unless the host cluster central density exceeds $> 2\times 10^8\Ms$ pc$^{-3}$. 

In models considering a seed mass of $m_{\rm seed} = 300\Ms$, the catastrophic growth can initiate already at $v_{\rm esc} \gtrsim 100$ km s$^{-1}$ and generally a fraction $f_{\rm 1000} \simeq 0.1-1$ of models eventually lead to a massive IMBH. For reference, in the most massive cluster ($M_{\rm cl} = 5\times10^7\Ms$) with the largest half-mass radius ($R_{\rm HM} = 3$ pc), a massive seed drives the formation of an IMBH with a mass at least $>10^3\Ms$ in a significant fraction of models, $f_{\rm 1000}= 0.73$. This fraction reduces to $0.04$($0$) for $m_{\rm seed} = 100\Ms$($30\Ms$).

\begin{figure*}
    \includegraphics[width=\textwidth]{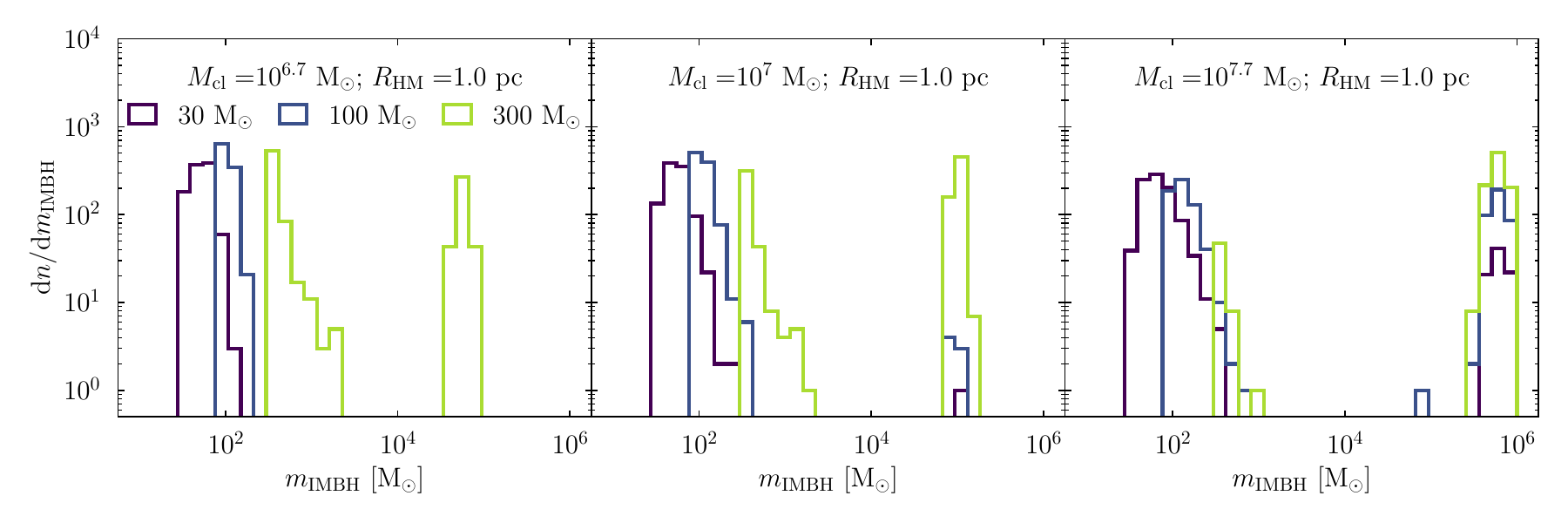}\\
    \includegraphics[width=\textwidth]{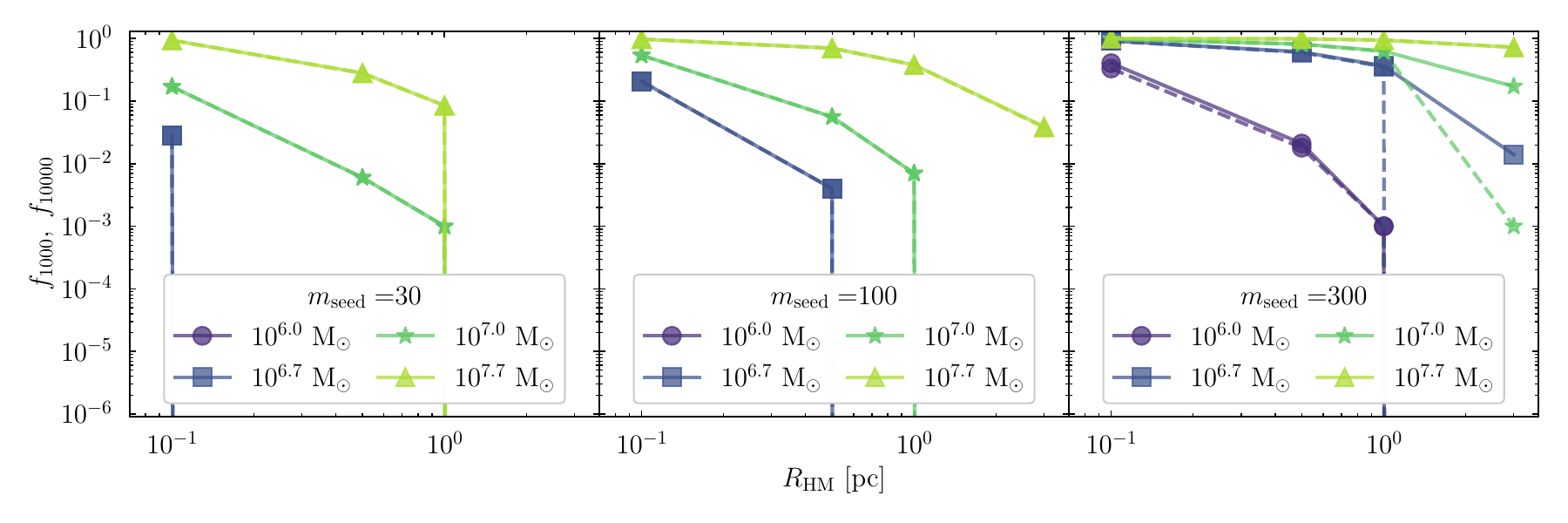}\\
    \caption{Top panel: Mass distribution of Pop III remnants at the last merger in clusters with an initial half-mass radius $R_{\rm HM} = 1$ pc and mass $M_{\rm cl} = 5\times10^6\Ms$ (left panel), $10^7\Ms$ (central panel), and $5\times10^7\Ms$ (right panel). Bottom panel: Fraction of models leading to an IMBH larger than $10^3$ ($f_{1000}$, straight lines) or $10^4$ ($f_{10000}$, dashed lines), for different cluster masses and for a seed mass $m_{\rm seed} = 30\Ms$ (left panel), $100\Ms$ (central panel), or $300\Ms$ (right panel).}
    \label{fig:mdis}
\end{figure*}

As already outlined by Figure \ref{fig:esca}, IMBHs in our models can reach masses as large as $10^6\Ms$, depending on the cluster escape velocity, which determines the likelihood for long merger chain, and mass, which regulates the total BH budget. To provide a clearer idea about the final IMBH masses, Figure \ref{fig:mdis} shows the distribution of IMBH masses taken at the last merger in three star clusters with an initial half-mass radius $R_{\rm HM} = 1$ pc and mass in the range $M_{\rm cl} = (0.5-5)\times 10^7\Ms$. The plot clearly shows how the cluster mass and the seed mass regulate the efficiency of IMBH growth and its final mass. 

In the least massive clusters, significant growth occurs only for initially massive seeds, whereas more massive clusters can nurture the growth of smaller seeds too. The narrow, high-mass peak observed in most models is populated by IMBHs that reached the maximum attainable mass, consuming the BH reservoir.

Nonetheless, the fraction of models leading to a massive IMBH is systematically larger for larger seed masses. The bottom panel of Figure \ref{fig:mdis} shows indeed the fraction of models leading to an IMBH of $>10^3\Ms$ and $>10^4\Ms$ as a function of the initial half-mass radius, for different values of the cluster and seed masses. Assuming $m_{\rm seed} = 300\Ms$ in clusters with mass $>10^6\Ms$ and half-mass radius $R_{\rm HM} \lesssim 1$ pc leads to an IMBH with mass $>10^4\Ms$ in $>35\%$ of the models, whereas this probability is much lower $0.1-10\%$ in clusters with smaller seeds.

Clearly, the IMBH masses resulting from our simulations do not account for possibly crucial long-term mechanisms, such as galaxy mergers, collisions among clusters, gas accretion. All these mechanisms can alter the IMBH mass growth, possibly boosting it (e.g. coherent gaseous accretion), or favoring the IMBH ejection (e.g. after merging with another IMBH captured in a galaxy or cluster merger event). Nonetheless, the IMBH mass spectrum described above provides us with a simple view on the maximum attainable mass in clusters purely dominated by dynamical processes, like GCs \citep{1989AJ.....97.1708L,2006AJ....132.1415B,2006MNRAS.365.1277V,2018MNRAS.481..627A}. 

\begin{figure*}
\centering
    \includegraphics[width=\textwidth]{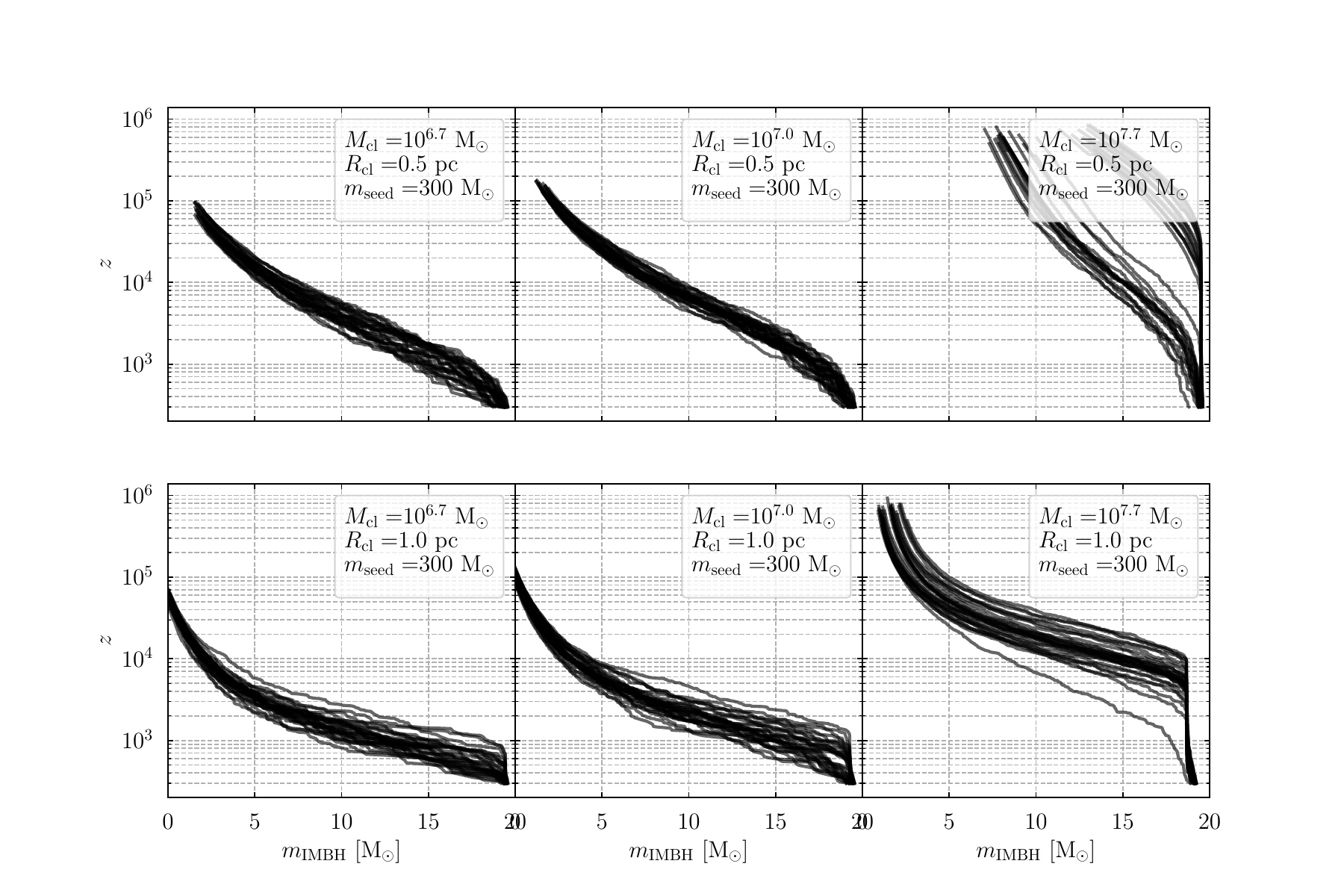}
    \caption{Mass of a central BH as a function of redshift for models with an initial density above $10^6\Ms$ pc$^{-3}$ and an initial seed mass of $m_{\rm seed} = 300\Ms$. For the sake of visibility, here we limit the number of tracks to 30.}
    \label{Fig:tree}
\end{figure*}

Figure \ref{Fig:tree} shows the ``merger tree'' of a sample of IMBHs that reach a mass of at least $10^3\Ms$ in different environments. From these plots, we can identify two regimes of IMBH growth, one ``shallow" and one ``steep". In the shallow growth regime the IMBH slowly increases its mass, exhausting the reservoir of BHs at low-redshift and reaching masses at $z\sim 10$ of $10^3-10^4\Ms$ (for cluster masses $>3\times10^6\Ms$). In the steep growth regime, which occurs in the most massive and dense clusters, the IMBH mass increases in a short time-span, only a few Myr, reaching masses $10^4-10^5\Ms$ at redshift $10-15$. 

\section{Population synthesis of massive star clusters and their impact on IMBH masses}
\label{app:models}

In this section, we investigate the impact of different initial conditions for massive star clusters on the IMBH mass distribution and occupation fraction. As a reference model, we assume that the cluster initial mass function follows a power-law and the initial half-mass radius scales with the cluster mass (see Sections \ref{sec:discussion} in the main text).  

Alternatively, we consider a log-normal mass distribution and half-mass radius distribution. For cluster masses, we assume a distribution with mean value $\mu_{\rm Mcl} \sim 5.2$ and dispersion $\sigma_{\rm Mcl} \sim 0.35$. For cluster radii, we adopt $\mu_{\rm Rcl} = 0.45$ and $\sigma_{\rm Rcl} = 0.25$. These choices lead to cluster properties that broadly resemble those of Galactic GCs \citep{1996AJ....112.1487H,2010arXiv1012.3224H,2018MNRAS.478.1520B}. Since this distribution is tailored to represent present-day cluster properties, we explore further models in which we either shift the mass distribution by 1 dex toward larger masses, and/or scale the initial half-mass radius by a factor between 2 and 10, to account for mild or significant expansion due to internal relaxation and the action of the galactic gravitational field \citep{2018MNRAS.478.1520B}. 

The combination of mass and half-mass radius distributions, and the relative fraction of clusters nurturing the growth of a BH seed through hierarchical mergers up to a minimum mass $m_{\rm IMBH} = 10^3\Ms$, $f_{\rm host}$, are summarised in Table \ref{tab:tab2}. We refer to models adopting observed GC properties as MW, power-law mass function models as PWL, and models relying on the \cite{2012A&A...543A...8M} mass-radius relation as MR. In all models, the desinence ``cor'' indicates a modification of the mass or radius to account for previous evolution.

\begin{table}[]
    \centering
    \caption{Fraction of GCs nurturing the IMBH growth}
    \begin{tabular}{ccc}
    \hline\hline
         Mass & Half-mass radius & $f_{\rm host}$ \\
    \hline         
		 PWL   & MR    & $2.5\times 10^{-3}$\\
         PWL   & MRcor & $1.9\times 10^{-2}$\\
		 MW    & MW    & $3.3\times 10^{-4}$\\		 
         MWcor & MW    & $4.2\times 10^{-2}$\\
         MWcor & MWcor & $2.8\times 10^{-1}$\\
    \hline
    \end{tabular}
    \label{tab:tab2}
\end{table}

The crucial impact of GCs' structural properties is evident, leading the fraction of clusters possibly nurturing the IMBH growth to vary between $f_{\rm host} = 3.8\times10^{-4}$ assuming current Galactic GC properties, to up to $f_{\rm host} = 0.28$ for clusters with masses distributed according to a power-law and assuming that clusters were more compact than at present. 

\begin{figure}
    \centering
    \includegraphics[width=0.5\linewidth]{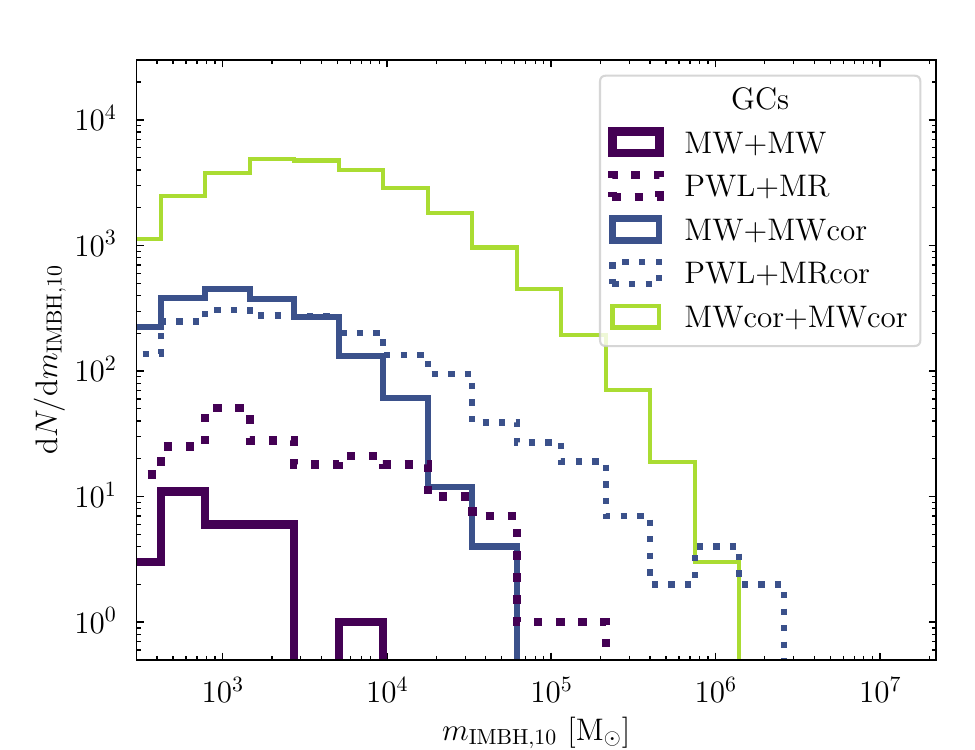}
    \caption{Mass distribution of IMBHs after 290 Myr of evolution for different globular cluster models. Solid steps refer to models adopting initial conditions drawn from observations of galactic globular clusters (purple), modified to take into account the radius expansion (blue) and the mass loss (green). Dotted steps refer to models adopting observational limits for young clusters (purple), modified to include cluster expansion (blue). }
    \label{fig:gcmas}
\end{figure}

Regarding the typical masses of the IMBHs growing in GCs, Figure \ref{fig:gcmas} shows the mass distribution for different GC models of IMBHs after 290 Myr from the beginning of our simulations. Current GC properties seem to disfavor the rapid growth of an IMBH, as only a handful among the densest clusters form IMBHs with $m_{\rm IMBH,10} = 10^3\Ms$. However, taking into account both the expansion and the mass loss causes a significant increase in the fraction of clusters that can host the IMBH formation, and an evident broadening of the distribution, with the peak shifting progressively toward values $ \sim5 \times 10^3\Ms$ and the tail extending up to $10^6\Ms$, corresponding to host clusters with a mass $M_{\rm cl} \sim 10^8\Ms$. The adoption of initial conditions adapted from observations of young clusters in stellar nurseries leads to a broader IMBH mass distribution compared to the previous model. Even without correcting the radius for possible previous evolution, we see that the $m_{\rm IMBH,10}$ distribution shows an evident peak around $10^3\Ms$ and a tail extending out to $10^5\Ms$. 

\section{Limit of IMBH masses in Cosmic Gems Arc and globular clusters}
\label{app:obs}

In this section we present the mass distribution of IMBH masses inferred from the observed masses and half-mass radii of a selected list of CGA and globular clusters.

For each cluster, we sample $5,000$ values of the cluster mass and half-mass radius, assuming the observed errors are distributed according to a Gaussian around the median value.
We use the properties to infer the IMBH mass over $290$ Myr of evolution through Equation \ref{eq:scal}. Note that this represents a lower limit in the case of old systems, like GCs. Note also that in some clusters, the IMBH growth is much faster, such that after 290 Myr it has already emptied the BH reservoir.

For CGA, we adopt observed masses and half-mass radii, since their small ages, $10-100$ Myr, suggest they underwent little dynamical evolution. For GCs, instead, we adopted the observed values for the mass scaled up to account for $70\%$ mass loss and we assigned an initial half-mass radius according to the \cite{2012A&A...543A...8M} relation. In this case, we applied our method to a sub-sample of GCs that have been identified as possible IMBH-hosts, namely $\Omega$ Centauri \citep{2010ApJ...710.1063V,2024Natur.631..285H,2025A&A...693A.104B}, $47$ Tucanae \citep{2017Natur.542..203K,2024A&A...682A..22D}, M62 \citep{2019ApJ...884L...9A}, Terzan $5$ \citep{2017ApJ...845..148P}, and NGC6388 \citep{2011A&A...533A..36L,2013ApJ...769..107L,2015A&A...581A...1L}.

\begin{figure*}
\centering
\includegraphics[width=0.48\columnwidth]{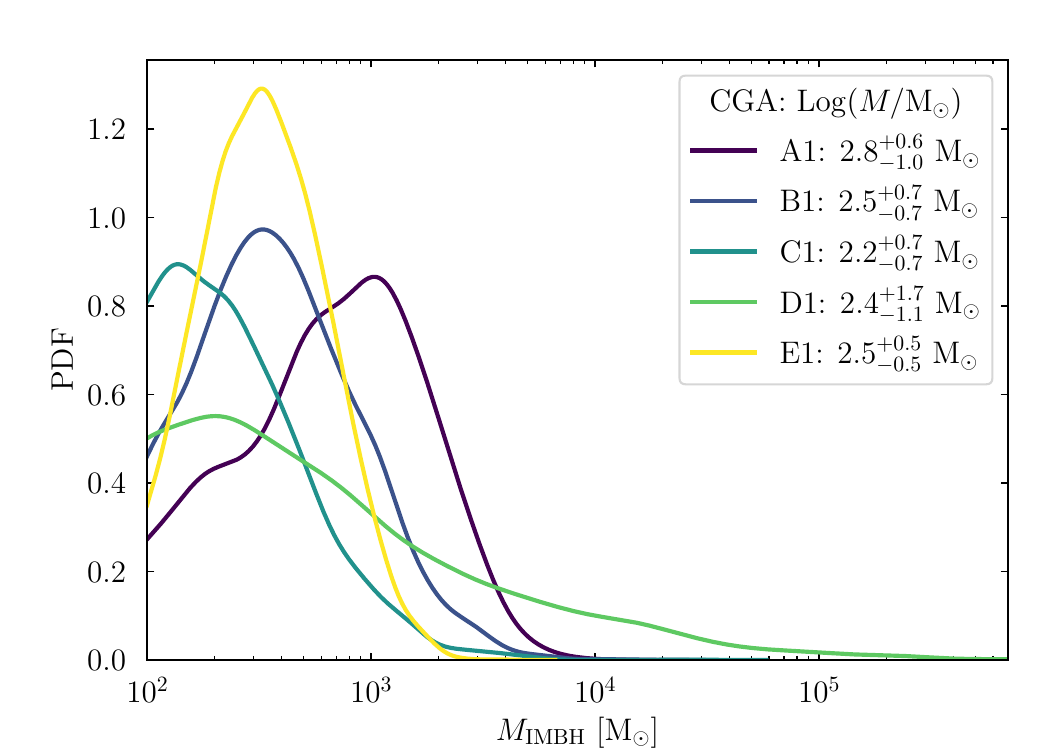}
\includegraphics[width=0.48\columnwidth]{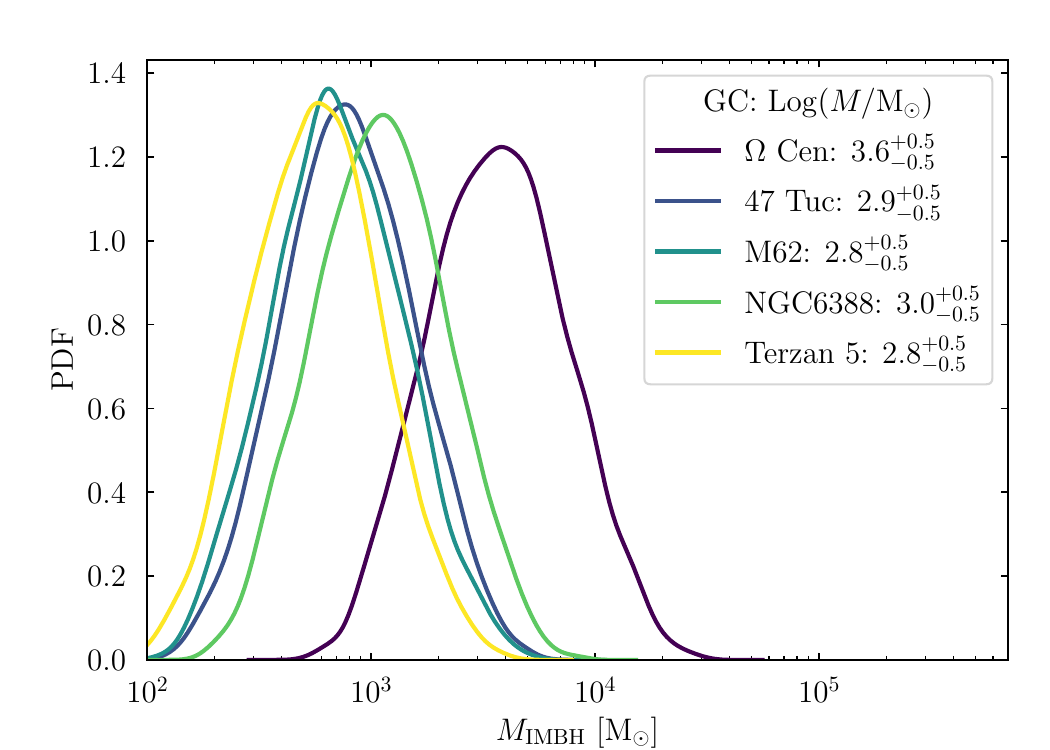}
\caption{Mass distribution of IMBHs formed after 290 Myr of evolution in CGA clusters (left panel) and in some GCs identified as IMBH hosts (right panel). For each cluster we list the IMBH median mass inferred from our models, with $90\%$ credible interval errors shown for the sake of clarity.}
\label{fig:gccga}
\end{figure*}

Figure \ref{fig:gccga} shows the mass distribution of the IMBHs in the simulated systems.

All CGA clusters exhibit long tails that extend below the limit set by our Pop~III seed mass, $m_{\rm seed} = 300\Ms$. For the densest ones, A1 B1, and E1, the IMBH has a $71\%,~54\%,~53\%$ probability to be heavier than $300\Ms$.

Regarding GCs, instead, the IMBH mass exceeds the Pop~III seed in $>82\%$ of the samples. Interestingly, the IMBH mass derived from our model falls in the ballpark of observations for most selected GCs. 

Stringent constraints on $\Omega$ Centauri IMBHs places the mass in the range $(6-8)\times10^3$ \citep{2024Natur.631..285H,2025A&A...693A.104B}, whereas our models returns $m_{\rm IMBH} = (1.3-12)\times 10^3\Ms$. 

Observations of pulsars dynamics and kinematic measurements in 47 Tuc place the IMBH mass in a broad range $(578-3,800)\Ms$ \citep{2017Natur.542..203K,2024A&A...682A..22D}, with our analysis suggesting $m_{\rm IMBH} = (300-2,500)\Ms$.

For the NGC6388 cluster, different observational methods yield IMBH masses varying in a broad range $\sim (5-17)\times10^3\Ms$ \citep{2011A&A...533A..36L,2013ApJ...769..107L,2015A&A...581A...1L}, whereas our model predicts $m_{\rm IMBH} < 3,200 \Ms$ at $90\%$ credible level. Similarly, for M62 cluster, for which pulsar timing measurments suggest an IMBH with mass $\sim 1,200-6,000\Ms$ \citep{2019ApJ...884L...9A}, and Terzan 5, where we expect $<4,000\Ms$ according to recent numerical explorations \citep{2024ApJ...975..268S}, our model predict $m_{\rm IMBH} < 2,000\Ms$ at $90\%$ credible level.


\clearpage

\bibliography{sample701}{}
\bibliographystyle{aasjournalv7}



\end{document}